\documentclass[a4paper,pra,twocolumn,showpacs,superscriptaddress,longbibliography]{revtex4-2}
\usepackage{amsmath,amscd,amsfonts,amssymb, color,bbm, bm, braket, xcolor, setspace, cancel, calc, amsthm}
\usepackage{ae}
\usepackage{physics}
\usepackage[T1]{fontenc}
\usepackage{mathptmx} 
\usepackage[cal=cm]{mathalfa}
\usepackage[ansinew]{inputenc}
\usepackage[caption=false]{subfig}
\usepackage{multirow}
\usepackage{array}
\usepackage[]{graphicx}
\usepackage{wrapfig}
\usepackage{makecell}
\usepackage{xparse}
\usepackage{dcolumn}
\usepackage[colorlinks=true, linkcolor=red, citecolor=blue, urlcolor=blue]{hyperref}

\newtheorem{prop}{Proposition}
\newtheorem{defin}{Definition}

\newtheorem{lem}{Lemma}
\newtheorem{cor}{Corollary}
\newtheorem{ex}{Example}
\graphicspath{ {./images1/} }

\newcommand{\move}[1]{\hspace{#1pt}} 
\newcommand{\Span}[1]{\operatorname{span}(#1)}

\newcommand{\si}[2]{
\ket{
{#1}}_{#2}}

\newcommand{\bi}[2]{
\Si{#1}{A}
\si{#2}{B}
}

\newcommand{\tri}[3]{
\Si{#1}{A}
\Si{#2}{B}
\si{#3}{C}
}

 \newcommand{\Si}[2]{
 \ket{
 {#1}}_{#2}}

\newcommand{\kphi}[2]{\ket{\phi_{#1}}_{#2}}
\newcommand{\kpsi}[2]{\ket{\psi_{#1}}_{#2}}

\newcommand{\plus}{\textbf{+}}
\newcommand{\minus}{\textbf{--}}

\newcommand{\supp}[1]{\operatorname{supp}(#1)}

\usepackage{longtable}

\begin{document}

\title{A Pure--Mixed State Dichotomy in the Activation of Nonlocality}

\author{Atanu Bhunia}
\email{atanu.bhunia31@gmail.com}
\affiliation{Physics and Applied Mathematics Unit, Indian Statistical Institute, 203 B.T. Road, Kolkata- 700108, India}
\author{Subrata Bera}
\email{98subratabera@gmail.com}
\affiliation{Department of Applied Mathematics, University of Calcutta, 92, A.P.C. Road, Kolkata- 700009, India}
\author{Indranil Biswas}
\email{indranilbiswas74@gmail.com}
\affiliation{Department of Applied Mathematics, University of Calcutta, 92, A.P.C. Road, Kolkata- 700009, India}
\author{Preeti Parashar}
\email{parashar@isical.ac.in}
\affiliation{Physics and Applied Mathematics Unit, 203 B.T. Road Indian Statistical Institute Kolkata, 700108}
\author{Indrani Chattopadhyay}
\email{icappmath@caluniv.ac.in}
\affiliation{Department of Applied Mathematics, University of Calcutta, 92, A.P.C. Road, Kolkata- 700009, India}
\author{Debasis Sarkar}
\email{dsarkar1x@gmail.com, dsappmath@caluniv.ac.in}
\affiliation{Department of Applied Mathematics, University of Calcutta, 92, A.P.C. Road, Kolkata- 700009, India}

\begin{abstract}
Quantum nonlocality in local state discrimination can serve as a resource for quantum cryptographic primitives such as quantum secret sharing and data hiding. It is therefore of considerable interest to activate hidden nonlocality in locally distinguishable sets via orthogonality preserving local measurements (OPLMs), a phenomenon known as the activation of hidden nonlocality. Although this phenomenon has been extensively studied for pure-state ensembles, a fundamental limitation arises in the many-copy scenario. Any set of $n$ mutually orthogonal pure states can be perfectly distinguished by adaptive LOCC using at most $n-1$ copies. Here, we overcome this limitation by constructing locally distinguishable mixed state ensembles whose nonlocality can be activated through OPLMs and persists for any finite number of copies. In particular, the resulting ensembles remain locally indistinguishable even across every bipartition, exhibiting genuine many-copy nonlocality. Our results exploit unextendibility beyond mutual orthogonality as a useful structural resource for activating many-copy quantum nonlocality, with potential applications to multipartite information hiding. In particular, choosing the support of one of the mixed states to be the subspace spanned by a suitable nonorthogonal unextendible product basis (nUPB) enables the construction of ensembles that remain indistinguishable even under PPT-POVMs. In contrast, the analogous construction based on an orthogonal unextendible product basis (oUPB) always admits a PPT-POVM that perfectly distinguishes the ensemble.

\end{abstract}

\date{\today}
\maketitle

\section{Introduction}
    
	Non-local properties of quantum systems have a class exclusive from Bell nonlocality \cite{Brunner2014}. Specifically, when a set of orthogonal quantum states cannot be perfectly distinguished by local operations and classical communication (LOCC), it reflects a fundamental nonlocal feature of quantum physics \cite{Bennett1999PB}. Local distinguishability of quantum states refers to the task of identifying a state from a set of prespecified orthogonal states shared among parties separated by arbitrary distances and LOCC being the only allowed class of operation \cite{Bennett1999UPB,Walgate2000,Virmani2001,Ghosh2001,Groisman2001,Walgate2002,DiVincenzo2003UPB,Horodecki2003,Fan2004,Ghosh2004,Nathanson2005,Watrous2005,Niset2006,Ye2007,Fan2007,Duan2007,Bandyopadhyay2009,Feng2009,Duan2010,Yu2012,Yang2013,Zhang2014,Bandyopadhyay2010,Yu2014,Bandyopadhyay2015,Bandyopadhyay2016,Bennett1996,Lo2001,Xin2008,Bandyopadhyay2009EC}. The nonlocality of orthogonal quantum states can be used for various practical purposes such as data hiding \cite{Terhal2001,DiVincenzo2002,Lami2021,DiVincenzo2003,Moreno2020,Lipinska2020,Lami2018,Hayden2005,Chattopadhyay2007}, quantum secret sharing \cite{Rahaman2015,Markham2008,Wang2017}, and similar applications. Consequently, 
	considerable attention has been paid to the study of local distinguishability of orthogonal quantum states and the exploration of the relationship between quantum nonlocality and entanglement \cite{Zhang2015,Wang2015,Chen2015,Yang2015,Zhang2016PRA,Xu2016multi,Zhang2016SciRep,Xu2016bi,Halder2019strongnonlocality,Halder2019peresset,Zhang2017,Xu2017,Wang2016,Cohen2008,Bandyopadhyay2018,Zhang2018,Halder2018,Yuan2020,Rout2019,Bhunia2021,Bhunia2023,Biswas2023,Zhang2019,Bhunia2022,Biswas2026}.

	In quantum information processing, one of the most important physical scenario occurs when a multipartite system is distributed to different parties separated by arbitrary distances. The parties perform multiple rounds of local measurements on their respective subsystems, each
	time globally broadcasting their measurement outcomes. Other parties then choose their measurement setups depending on the outcomes.
	This continues either a finite number of rounds as fixed beforehand, or until the task is completed.
	This class of operations is known as LOCC \cite{Chitambar2014}. From an experimental perspective, LOCC operations have a natural attraction since local quantum measurements are easier to perform on a composite system and are less resource consuming than their nonlocal counterparts. In fact, on a more fundamental level, LOCC is linked to the very notion of entanglement since entanglement is precisely the multipartite correlations that cannot be generated by LOCC \cite{Horodecki2009}. However, despite this general importance, the class of LOCC is still not satisfactorily understood.

	Local distinguishability of quantum states plays an important role in studying the restrictions of LOCC. In 2000 Walgate et al.~\cite{Walgate2000} have evinced that any two orthogonal multipartite pure states can be perfectly distinguished by allowing LOCC. Nevertheless, if there are more than two orthogonal pure states, then there can be local indistinguishability. The local indistinguishability of a set of pairwise orthogonal multipartite states is a signature of nonlocality showed by those states. 
	Since entanglement is intrinsically
	connected to nonlocality, one can assume that mutually orthogonal product states can be perfectly distinguished by LOCC. However, entanglement is not necessary for local indistinguishability of quantum states \cite{Bera2026imaginarity,Bennett1999PB,Bennett1999UPB,Zhang2015,Wang2015,Chen2015,Yang2015,Zhang2016PRA,Xu2016multi,Zhang2016SciRep,Xu2016bi,Bhunia2023, Biswas2023, Halder2019strongnonlocality,Halder2019peresset,Zhang2017,Xu2017,Wang2016,Cohen2008,Zhang2019,Bandyopadhyay2018,Zhang2018,Halder2018,Yuan2020,Rout2019,Bhunia2021,Bhunia2022,Bhunia2024,Biswas2025,Bhunia2025}. In 1999 Bennett et al.~\cite{Bennett1999PB} first exhibited a set of nine pure product states in a two-qutrit system, which cannot be perfectly distinguished by LOCC and presented the phenomenon of ``nonlocality without entanglement''. The result indicates that entanglement is not a requisite factor of local indistinguishability of quantum states. This shows that the absence of entanglement is not sufficient to ensure the local accessibility of information. 
	Furthermore, there is an incomplete basis for demonstrating the phenomenon of nonlocality without entanglement, commonly known as unextendible product basis (UPB). It is defined by a set of mutually orthogonal product states satisfying the condition that the orthogonal complement of the subspace, spanned by all these product states, contains no product states. 
    This set of states cannot be extended to a complete basis even in the extended Hilbert space by adding product states to it while preserving the orthogonality of the set; therefore, it cannot be accurately distinguished by LOCC \cite{Bennett1999UPB}. The orthogonal complement of UPB forms a completely entangled subspace (CES). Each states within it play a central role in virtually any information processing protocol in quantum networks, for example quantum teleportation or quantum key distribution (see, e.g., \cite{Bennett1993,Horodecki2007,Shor1997,Schindler2011}) and the normalized full rank projector onto the subspace is a mixed state which uncovers a captivating phenomenon known as bound entanglement \cite{Bennett1999UPB,DiVincenzo2003UPB}.
    
    Such an idea of unextendibility becomes crucial for constructing an indistinguishable set of two orthogonal states when one of them is necessarily a mixed state. In \cite{Bandyopadhyay2011} the author proved that any bipartite orthogonal ensemble which contains the normalized projector onto a UPB subspace is conclusively locally indistinguishable under LOCC. Such an ensemble becomes more interesting when he proved that such an ensemble cannot be identified even if many copies of the states are shared among the local observers. The mixed state necessarily role play to exhibit such many copy nonlocal scenario, because any $n$ pure states are always localy distinguishable when $n-1$ copies of the states are avilable. There are several ensembles which are locally indistinguishable in many copy scenario. Constructionwise they look different, but if we consider only LOCC indistinguishability property then many of them are connected to the general notion of orthogonal product states that form a UPB. Fortunately, it was pointed out in \cite{Halder2024} that the orthogonality condition is unnecessary for us to construct such many-copy locally indistinguishable ensembles. A set of nonorthogonal Product states whose orthogonal complement does not contain any product states is defined to be nonorthogonal UPB (nUPB) \cite{Demianowicz2018}. The use of nUPBs has far-reaching consequences for various state discrimination scenarios. In particular, Halder \textit{et al.} showed that the orthogonal ensemble $\mathcal{E}\equiv\{\ket{\psi},\rho\}$, where $\rho$ is supported on the subspace spanned by an nUPB of maximum cardinality and $\ket{\psi}$ spans its one-dimensional orthogonal complement, remains indistinguishable by PPT-POVMs even in the many-copy scenario \cite{Halder2024}. Since the complementary subspace is spanned by an entangled pure state, no PPT state can be supported entirely on this one-dimensional subspace. In contrast, this obstruction does not arise for an orthogonal UPB (oUPB), since the normalized projector onto its orthogonal complement is known to be a PPT entangled state \cite{Bennett1999UPB,DiVincenzo2003UPB}. Consequently, the projectors onto the span of an oUPB and its orthogonal complement constitute a PPT measurement, ensuring that the ensemble $\mathcal{E}$ can always be perfectly distinguished by a PPT-POVM in this case.

    In a multipartite system, the landscape of nonlocality is considerably richer than in the bipartite setting. In such scenarios, data breaches may involve collaborative attacks by several parties and thereby demand more robust cryptographic protocols. Local indistinguishability across every bipartition serves this purpose particularly well. Such form of nonlocality is termed genuine nonlocality where "genuine" stands for "all bipartitions", in analogy with the well-known definition of genuine multipartite entanglement. In this case, the globally encoded information remains inaccessible under the situation where not all subsystems are joined together. The strongest form of nonlocality in this context arises when the parties cannot eliminate even a single state from the associated ensemble across any bipartition. Such an ensemble is known as a strongly nonlocal set \cite{Halder2019strongnonlocality,Bhunia2024,Bera2026}. In this setting, even partial information remains inaccessible under collaborative group attacks without destroying the entire encryption. Strong nonlocality implies genuine nonlocality; however, the converse holds only for sets of cardinality $n\leqslant 3$. 
    
    Recently, the authors of Ref. \cite{Xiong2026}  identified the minimum cardinality required to achieve genuine nonlocality in the many-copy scenario. In particular, they discussed the possible existence of a pair of states, one of which is supported on a subspace spanned by mutually orthogonal product states that are unextendible across every bipartition of the subsystems. Such an incomplete basis of multipartite product states is referred to as a genuinely unextendible product basis (GUPB). However, until recently, the existence of GUPBs remained unresolved, with several works establishing no-go results and constraints on their possible constructions \cite{Demianowicz2022,Shi2023,Demianowicz2026}. This question was eventually settled by Mao-Sheng Li, who established the existence of GUPBs for arbitrary numbers of parties $N\geqslant 3$ through a general construction based on maximum-distance-separable (MDS) codes \cite{Li2026}. The smallest instance of this construction, however, requires a local dimension of $d=33$. Shortly thereafter, Shi et al. overcame this dimensional limitation by providing an explicit construction of a GUPB in the $\mathbb{C}^3\bigotimes\mathbb{C}^3\bigotimes\mathbb{C}^3$ system. Their construction is based on a graph-theoretic approach involving a computer-assisted search, followed by exact verification. Whether a simpler construction based on conventional tile structures is possible remains an interesting open question. Importantly, the authors of Ref. \cite{Xiong2026} also pointed out that the orthogonality condition is unnecessary for exhibiting genuine nonlocality in the many-copy scenario. Such a set is referred to hereafter as a nonorthogonal GUPB (nGUPB). The existence of such sets had already been established in Ref. \cite{Demianowicz2018}. Any orthogonal ensemble containing the normalized projector onto the subspace spanned by an nGUPB remains locally indistinguishable across every bipartition, even in the many-copy scenario. Such nonlocality makes the resulting construction robust against random authentication and data fraud, even when all but one of the parties are compromised, irrespective of how many copies of the encrypted data are accessible to them.

    The local indistinguishability of quantum states has been, therefore, treated as a immense resource because of its practical application in quantum cryptography primitives such as data hiding \cite{Terhal2001,DiVincenzo2002} and secret sharing \cite{Rahaman2015,Markham2008,Wang2017}. It should not be thought, however, that locally distinguishable sets cannot be considered a resource from this perspective. But how can the parties securely encode information when they initially share the states of a locally distinguishable set? This question has become an area of immense interest among researchers in recent years. To achieve this, the parties must perform local measurements in such a way that the post-measurement states belong to a locally indistinguishable set. For this purpose, they can only be allowed to perform orthogonality-preserving local measurements (OPLM); otherwise, the encoded information will be lost forever, since a set of quantum states is perfectly distinguishable, even by global measurements, if and only if its constituent states are mutually orthogonal. This is what the authors of Refs. \cite{Bandyopadhyay2021,Bera2024,Bhunia2026,Bhunia2026incompleteness,Das2026Soumajit,Das2026Srijani} recently explored. To avoid trivial constructions, the authors considered sets without local redundancy and termed such a phenomenon "genuine activation of hidden nonlocality". They defined an orthogonal set to be locally redundant if it remains orthogonal after discarding one or more subsystems; otherwise, it is locally irredundant. The term `genuine' refers to the activation of hidden nonlocality from a locally irredundant set.

    However, all such studies mostly concentrated on pure states and one-copy state discrimination perspectives. In this manuscript, we explore many-copy activation of ensembles of mutually orthogonal states, with at least one state being mixed. Section \ref{S2} presents the preliminaries, including some basic definitions relevant to our research. Section \ref{S3} introduces the definitions and examples of different UPBs. In Section \ref{S4}, we provide explicit examples of locally distinguishable sets that are free from local redundancy. In Section \ref{S5}, we establish several lemmas that support our main results. Section \ref{S6} presents our main results on many-copy activation in several stronger nonlocality scenarios. Finally, we conclude in Section \ref{S7}.
    
	
	\section{Preliminaries}
	\label{S2}
    For brevity, we omit normalization factors in the expressions for the state vectors. Throughout the paper, whenever we write $\ket{\cdot}$, it is understood to denote the corresponding normalized state vector. In this section, we will first review some of the definitions which are used throughout the following sections.

    \begin{defin}[POVM]
	A measurement on a $d$-dimensional quantum system can be expressed as a set of positive operator-valued measure (POVM) elements $\left\{M_k\right\}_k$. These elements are the positive semidefinite Hermitian matrices that satisfy the completeness relation $\sum_k M_k=\mathrm{I}_d$, where $\mathrm{I}_d$ is the identity matrix of order $d$. 
    \end{defin}
    
	\begin{defin}[Tivial vs nontrivial measuerements]
		\cite{Walgate2002, Halder2018} If all the POVM elements of a measurement structure, corresponding to a discrimination task of a given set of states, are proportional to the identity matrix, then such a measurement is not useful to extract information for this task and is called a $trivial\;measurement$. On the other hand, if not all POVM elements of a measurement
		are proportional to the identity matrix then the measurement is said to be a \emph{nontrivial measurement}.
	\end{defin}
    
	\begin{defin}[OPLM] \cite{Walgate2002, Halder2018} Consider a local measurement to distinguish a fixed set of pairwise orthogonal quantum states. After performing that measurement, if the post measurement states are also	pairwise orthogonal to each other then such a measurement is said to be an $orthogonality-preserving\; local\;measurement$ (OPLM).
	\end{defin}
	\begin{defin}[Local irreducibility]
		\cite{Halder2019strongnonlocality} A set of orthogonal quantum states is $locally\; irreducible$ if it is not possible to eliminate one or more quantum states from the set by nontrivial orthogonality-preserving local measurements.
	\end{defin}
	\begin{defin}[Local indistinguishability]
		A set of orthogonal quantum states is locally indistinguishable if it may possible to eliminate one or more states from the set by OPLM, but it is not possible to distinguish completely the whole set by nontrivial OPLM.
	\end{defin} 
    \noindent Therefore, it is by definition implied that all locally irreducible states are locally indistinguishable but the converse is not true.
	
	\begin{defin}[Local activation]
		A locally distinguishable set $\mathcal{S}$ of multipartite orthogonal states is said to be locally activable if it can be transformed to a set of locally indistinguishable orthogonal states via OPLM.    
	\end{defin} 

    \section{Unextendibility and orthogonality}
\label{S3}
    \begin{defin}[UPB]
    Let there be given a set of fully product vectors
\begin{equation}
\mathcal{U}=\left\{
|\psi_i\rangle \equiv
|\varphi_i\rangle_{A_1}\otimes\cdots\otimes|\xi_i\rangle_{A_N}
\right\}_{i=1}^{n},
\end{equation}
where
$$
|\psi_i\rangle\in\mathcal{H}_{d_1}\otimes\cdots\otimes\mathcal{H}_{d_N}=\mathcal{H},
$$
with the property that it spans a proper subspace of $\mathcal{H}$, i.e.,
$$
n<d_1\cdots d_N,
$$
and no fully product vector exists in the complement of its span. If the elements of $\mathcal{U}$ are mutually orthogonal, then $\mathcal{U}$ is called an orthogonal unextendible product basis (oUPB). On the other hand, if they are not mutually orthogonal, $\mathcal{U}$ is called a nonorthogonal unextendible product basis (nUPB). Throughout this work, the term UPB refers to both types of sets, irrespective of their orthogonality.
\end{defin}

\subsection{oUPBs}

An oUPB provides a fundamental example of the tension between orthogonality and local distinguishability. Although its members are mutually orthogonal and hence perfectly distinguishable by a global measurement, the unextendibility condition prevents them from being perfectly distinguished by LOCC. The first explicit example of this phenomenon was introduced by Bennett et al., who constructed a set of five orthogonal product states in a $3\otimes3$ system, commonly known as the Bennett UPB \cite{Bennett1999UPB}. We present this construction explicitly below.

\begin{ex}[$3\otimes3$]
\begin{equation}
\begin{array}{l}
\hfill\mathcal{U}_{1}\\
\hline\\[-14pt]
\kphi{1}{AB}\move{2}= \bi{0}{0-1},\\
\kphi{2}{AB}\move{2}= \bi{2}{1-2},\\
\kphi{3}{AB}\move{2}= \bi{1-2}{0},\\
\kphi{4}{AB}\move{2}= \bi{0-1}{2},\\
\kphi{5}{AB}\move{2}= \bi{0+1+2}{0+1+2},\\
 \end{array}
\end{equation}
\end{ex}

The above construction takes place in a $3\otimes3$ Hilbert space, which is the lowest-dimensional bipartite system in which an oUPB can exist. However, mutual orthogonality is not essential for unextendibility. By relaxing this requirement, unextendible sets of product states can be constructed even in lower-dimensional systems, such as $2\otimes2$ and $2\otimes3$. This motivates the study of nUPBs, which we discuss next.


\subsection{nUPBs}

We first consider an nUPB in the smallest bipartite system, namely $2\otimes2$. The construction consists of three product states that are not mutually orthogonal. This provides the simplest example illustrating that unextendibility does not require mutual orthogonality.

\begin{ex}[$2\otimes2$]
    \begin{equation}
\begin{array}{l}
\hfill\mathcal{U}_{2}\\
\hline\\[-14pt]
\kphi{1}{AB}\move{2}= \bi{0}{0},\\
\kphi{2}{AB}\move{2}= \bi{1}{1},\\
\kphi{3}{AB}\move{2}= \bi{\plus}{\plus},
\end{array}
\end{equation}
\end{ex}

We next consider an nUPB in a $2\otimes3$ system, consisting of four nonorthogonal product states. Notably, four is the minimum number of product states required to construct an nUPB in this system.

\begin{ex}[$2\otimes3$]
    \begin{equation}
\begin{array}{l}
\hfill\mathcal{U}_{3}\\
\hline\\[-14pt]
\kphi{1}{AB}\move{2}= \bi{0}{0},\\
\kphi{2}{AB}\move{2}= \bi{1}{1},\\
\kphi{3}{AB}\move{2}= \bi{0-1}{2},\\
\kphi{4}{AB}\move{2}= \bi{0+1}{0+1+2},
\end{array}
\end{equation}
\end{ex}

\noindent For multipartite systems, unextendibility can be strengthened by requiring the absence of additional product vectors not only with respect to the full multipartite product structure but also across every bipartition of the subsystems. This stronger form of unextendibility is particularly relevant when nonlocality is required to persist under arbitrary groupings of the parties. Specifically, a set of fully product states is said to be genuinely unextendible if, for every nontrivial bipartition $P|\bar{P}$ of the parties, the orthogonal complement of the span of the set contains no state that is product across this bipartition. Thus, unextendibility is preserved irrespective of how the parties are divided into two groups. Such sets are known as genuinely unextendible product bases (GUPBs), which we define formally below.


\begin{defin}[GUPB]
Let there be given a set of fully product vectors
$$
\mathcal{U}=\left\{
|\psi_i\rangle=
|\varphi_i\rangle_{A_1}\otimes\cdots\otimes|\xi_i\rangle_{A_N}
\right\}_{i=1}^{n}.
$$
The set $\mathcal{U}$ is a GUPB, if for every nontrivial bipartition $P|\bar{P}$ of the parties,
\[
\operatorname{span}(\mathcal{U})^\perp
\]
contains no state of the form
\[
|\alpha\rangle_{P}\otimes|\beta\rangle_{\bar{P}}.
\]
If the elements of $\mathcal{U}$ are mutually orthogonal, then $\mathcal{U}$ is called an orthogonal GUPB (oGUPB). Otherwise, it is called a nonorthogonal GUPB (nGUPB). Throughout this work, we use the term GUPB to refer to both types of sets, irrespective of their orthogonality.
\end{defin}

\subsection{oGUPBs}

Recently, Mao-Sheng Li established the existence of GUPBs for an arbitrary number $N\geq3$ of parties through a general construction based on maximum-distance-separable (MDS) codes \cite{Li2026}. For three parties, the construction permits the minimum local dimension $d_A=d_B=d_C=3$, although the smallest explicit instance obtained from this construction is a GUPB of cardinality $34607$ in $(\mathbb{C}^{33})^{\otimes3}$, making the resulting realization highly abstract and large. Shortly thereafter, Shi \textit{et al.} constructed an explicit GUPB of cardinality $14$ in $(\mathbb{C}^{3})^{\otimes3}$ and proved that $3\times3\times3$ is the smallest tripartite Hilbert space in which a GUPB can exist, while $14$ is the minimum possible cardinality in this space \cite{Shi2026}. Since the latter construction provides an explicit realization in the minimum-dimensional system with the minimum cardinality, we present it below.


\begin{ex}[$3\otimes3\otimes3$]
Now consider the tripartite set $\mathcal{U}_{4} =\{\kphi{i}{AB}\}_{i=1}^{14}\}\in \mathbf{\mathbf{C}^3 \otimes \mathbf{C}^3\otimes \mathbf{C}^3}$, where 
\begin{equation}
\begin{array}{l}
\hfill\mathcal{U}_{4}\\
\hline\\[-14pt]
\{\kphi{i}{ABC}\move{2}= \tri{\alpha_i}{\beta_i}{\gamma_i}\}_{i=1}^{14},
 \end{array}
\end{equation}
where $\alpha_i$, $\beta_i$, and $\gamma_i$ represent row vectors of the coefficients with respect to the standard basis $\{\ket{j}\}$ of Alice's, Bob's, and Charlie's subsystems, respectively. The corresponding row vectors are given by
\begin{longtable}{c|c|c|c}
$i$ & $\alpha_i$ & $\beta_i$ & $\gamma_i$\\
\hline
\endfirsthead

$i$ & $\alpha_i$ & $\beta_i$ & $\gamma_i$\\
\hline
\endhead

1  & $(0,-1,2)$  & $(0,0,1)$    & $(1,0,0)$\\
2  & $(1,0,0)$   & $(-1,1,2)$  & $(2,1,-1)$\\
3  & $(0,2,-1)$  & $(1,0,0)$    & $(2,1,-1)$\\
4  & $(0,1,0)$   & $(0,-1,2)$   & $(0,1,0)$\\
5  & $(1,2,1)$   & $(1,0,-1)$   & $(1,0,2)$\\
6  & $(1,0,0)$   & $(1,-1,1)$   & $(1,3,0)$\\
7  & $(1,-1,1)$  & $(1,0,0)$    & $(3,-1,5)$\\
8  & $(1,0,-1)$  & $(1,0,-1)$   & $(0,1,1)$\\
9  & $(0,0,1)$   & $(0,1,0)$    & $(1,1,0)$\\
10 & $(1,0,-1)$  & $(1,1,0)$    & $(1,-1,1)$\\
11 & $(-1,1,2)$ & $(1,-1,1)$   & $(0,0,1)$\\
12 & $(1,-1,1)$  & $(0,2,-1)$   & $(0,0,1)$\\
13 & $(1,1,0)$   & $(1,2,1)$    & $(0,1,1)$\\
14 & $(0,1,0)$   & $(0,1,0)$    & $(1,0,0)$\\

\end{longtable}
\end{ex}

The explicit oGUPB construction above demonstrates that genuine unextendibility can be achieved while retaining mutual orthogonality of the constituent product states. However, orthogonality is not a necessary condition for unextendibility. By relaxing this constraint, one can construct product-state sets whose span still excludes every product state across each bipartition, while the members of the set are no longer mutually orthogonal. Such sets are particularly relevant when considering nonorthogonal ensembles and their associated many-copy nonlocality. 

\subsection{nGUPBs}

The existence of nGUPBs was established by Demianowicz and Augusiak, who constructed several classes of nGUPBs whose complementary subspaces are genuinely entangled for arbitrary numbers of parties and local dimensions \cite{Demianowicz2018}. These constructions demonstrate that nonorthogonality can play an essential role in extending the notion of unextendibility beyond the orthogonal setting. In particular, the presence of qubit subsystems imposes additional restrictions, for which the nonorthogonality of the product states cannot in general be dispensed with \cite{Demianowicz2018}. More recently, the connection between such nonorthogonal structures and genuine many-copy nonlocality has been explored in Ref.~\cite{Xiong2026}.

\begin{ex}[$2\otimes2\otimes2$]
    \begin{equation}
\begin{array}{l}
\hfill\mathcal{U}_{5}\\
\hline\\[-14pt]
\kphi{1}{ABC}\move{2}= \tri{0}{1}{\minus},\\
\kphi{2}{ABC}\move{2}= \tri{1}{\minus}{0},\\
\kphi{3}{ABC}\move{2}= \tri{\minus}{0}{1},\\
\kphi{4}{ABC}\move{2}= \tri{\plus}{\plus}{\plus},\\
\kphi{5}{ABC}\move{2}= \tri{\minus}{\minus}{\minus},
 \end{array}
\end{equation}
\end{ex}



\section{Local redundancy and distinguishability}
\label{S4}
\renewcommand{\si}[2]{
\ket{\mathbf
{#1}}_{#2}}

\begin{defin}[Local redundancy]
    A set of mutually orthogonal pure states
is said to be locally redundant if and only if the orthogonality
among its states is preserved even after discarding
one or more subsystems.
\end{defin} 

Such sets exhibit trivial activation phenomena, as discussed extensively in Ref. \cite{Gupta2023}. Note that:
\begin{enumerate}
    \item[(a)] Sets containing locally irredundant subsets automatically avoid local redundancy.\label{cond_a}
    \item[(b)] Local redundancy is impossible when every local dimension of the corresponding system is prime.\label{cond_b}
\end{enumerate}

We now construct a class of locally distinguishable sets that are free from local redundancy. These sets will be useful as building blocks for constructing locally activable sets in the subsequent analysis. 

\begin{ex}[$3\otimes6$]
In particular, consider the bipartite set $\mathcal{S}_1 =\{\kphi{i}{AB}\}_{i=1}^{5}\cup\{\kpsi{}{AB}\}\in \mathbf{\mathbf{C}^3 \otimes \mathbf{C}^6}$, where
\begin{equation}
\begin{array}{l}
\hfill\mathcal{S}_{1}\\
\hline\\[-14pt]
\kphi{1}{AB}\move{2}= \bi{0}{0-1-3-5},\\
\kphi{2}{AB}\move{2}= \bi{2}{1-2-3-4},\\
\kphi{3}{AB}\move{2}= \bi{1-2}{0+5},\\
\kphi{4}{AB}\move{2}= \bi{0-1}{2-4},\\
\kphi{5}{AB}\move{2}= \bi{0+1+2}{0+1+2-3+4+5},\\
\kpsi{}{AB}\move{2}= \bi{0}{0+1+3-5}-\bi{0+1}{2-4}
 \end{array}
\end{equation}
\end{ex}
    
It is quite straightforward to show that the set $\mathcal{S}_1$ considered above is free from local redundancy. We can avoid the local subsystem of Alice as it is prime. Bob's system, on the other hand, can be considered to be the composition of a qubit ($b_1$) and a qutrit subsystem ($b_2$). Precisely, $\si{0}{B}:=$ $\Si{00}{b_1 b_2}$, $\si{1}{B}:=$ $\Si{01}{b_1 b_2}$, $\si{2}{B}:=$ $\Si{02}{b_1 b_2}$, $\si{3}{B}:=$ $\Si{10}{b_1 b_2}$, $\si{4}{B}:=$ $\Si{11}{b_1 b_2}$, $\si{5}{B}:=$ $\Si{12}{b_1 b_2}$. Take two states, $\kphi{3}{AB}$ and $\kphi{4}{AB}$. When any of the subparts $b_1$ or $b_2$ of Bob's system for both states is discarded the reduced states will be nonorthogonal. This implies the set $\mathcal{S}_1$ is free from local redundancy.
	 
Now we will show that the set $\mathcal{S}_1$ is locally distinguishable.
	 \begin{prop}
	 	 The set $\mathcal{S}_{1}$ is perfectly distinguishable by LOCC.
         \label{prop_S_1}
	\end{prop}
\begin{proof}
Consider the basis $\{\si{0-1-3-5}{B}$, $\si{1-2-3-4}{B}$, $\si{0+5}{B}$, $\si{2-4}{B}$, $\si{1+2-3+4}{B}$, $\si{0+1+3-5}{B}\}$ on Bob's subsystem. Bob performs the projective measurement $\mathcal{M}_{B}=\{P_{1},P_{2},P_{3},P_{4},P_{5},P_{6}\},$ where $P_{j}=|b_{j}\rangle\langle b_{j}|$ and $\{|b_j\rangle\}_{j=1}^{6}$ denotes the above basis. 

For each possible measurement outcome, the corresponding projection either uniquely identifies one of the states in $\mathcal{S}_{1}$ or leaves a pair of mutually orthogonal candidate states. In the latter case, the remaining two states can be perfectly distinguished by a suitable local measurement as established in \cite{Walgate2000}. Thus, irrespective of the measurement outcome, the state can be identified with certainty by a sequence of LOCC. 
\end{proof}

\begin{ex}[$2\otimes4$]
Now consider the bipartite set $\mathcal{S}_2 =\{\kphi{i}{AB}\}_{i=1}^{3}\cup\{\kpsi{}{AB}\}\in \mathbf{\mathbf{C}^2 \otimes \mathbf{C}^4}$, where
\begin{equation}
\begin{array}{l}
\hfill\mathcal{S}_{2}\\
\hline\\[-14pt]
\kphi{1}{AB}\move{2}= \bi{0}{0-3},\\
\kphi{2}{AB}\move{2}= \bi{1}{1+2},\\
\kphi{3}{AB}\move{2}= \bi{0+1}{0+1-2+3},\\
\kpsi{}{AB}\move{2}= \bi{0}{1+2}-\bi{1}{0-3}
 \end{array}
\end{equation}
    \end{ex}

Similar to the previous example, we can avoid the local subsystem of Alice, as it is prime. Bob's system, on the other hand, can be considered as the composition of two qubit subsystems ($b_1b_2$). Precisely, $\si{0}{B}:=$ $\Si{00}{b_1 b_2}$, $\si{1}{B}:=$ $\Si{01}{b_1 b_2}$, $\si{2}{B}:=$ $\Si{10}{b_1 b_2}$, $\si{3}{B}:=$ $\Si{11}{b_1 b_2}$. Take two states, $\kphi{1}{AB}$ and $\kphi{3}{AB}$. When any of the subparts $b_1$ or $b_2$ of Bob's system for both states is discarded the reduced states will be nonorthogonal. This implies the set $\mathcal{S}_2$ is free from local redundancy.

Now we will show that the set $\mathcal{S}_2$ is locally distinguishable.
	 \begin{prop}
	 	 The set $\mathcal{S}_{2}$ is perfectly distinguishable by LOCC.
         \label{prop_S_2}
	\end{prop}
\begin{proof}
Consider the basis $\{\si{0\pm3}{B}$, $\si{1\pm2}{B}\}$ on Bob's subsystem. Bob performs the projective measurement $\mathcal{M}_{B}=\{P_{1},P_{2},P_{3},P_{4}\},$ where $P_{j}=|b_{j}\rangle\langle b_{j}|$ and $\{|b_j\rangle\}_{j=1}^{4}$ denotes the above basis. 

For each possible measurement outcome, the corresponding projection either uniquely identifies one of the states in $\mathcal{S}_{2}$ or leaves a pair of mutually orthogonal candidate states. In the latter case, the remaining two states can be perfectly distinguished by a suitable local measurement as established in \cite{Walgate2000}. Thus, irrespective of the measurement outcome, the state can be identified with certainty by a sequence of LOCC. 
\end{proof}

\begin{ex}[$2\otimes6$]
Now consider the bipartite set $\mathcal{S}_3 =\{\kphi{i}{AB}\}_{i=1}^{4}\cup\{\kpsi{}{AB}\}\in \mathbf{\mathbf{C}^2 \otimes \mathbf{C}^6}$, where
    \begin{equation}
\begin{array}{l}
\hfill\mathcal{S}_{3}\\
\hline\\[-14pt]
\kphi{1}{AB}\move{2}= \bi{0}{0-5},\\
\kphi{2}{AB}\move{2}= \bi{1}{1+3},\\
\kphi{3}{AB}\move{2}= \bi{0-1}{2+4},\\
\kphi{4}{AB}\move{2}= \bi{0+1}{0+1+2-3+4+5},\\
\kpsi{}{AB}\move{2}= \bi{0}{1+3}-\bi{1}{0-5}
\end{array}
\end{equation}
\end{ex}

Similar to the previous examples, we can avoid the local subsystem of Alice, as it is prime. Bob's system, on the other hand, can be considered as a qubit-qutrit subsystem ($b_1b_2$). Precisely, $\si{0}{B}:=$ $\Si{00}{b_1 b_2}$, $\si{1}{B}:=$ $\Si{01}{b_1 b_2}$, $\si{2}{B}:=$ $\Si{02}{b_1 b_2}$, $\si{3}{B}:=$ $\Si{10}{b_1 b_2}$, $\si{4}{B}:=$ $\Si{11}{b_1 b_2}$, $\si{5}{B}:=$ $\Si{12}{b_1 b_2}$. Take two states, $\kphi{1}{AB}$ and $\kphi{3}{AB}$. When any of the subparts $b_1$ or $b_2$ of Bob's system for both states is discarded the reduced states will be nonorthogonal. This implies the set $\mathcal{S}_3$ is free from local redundancy.

Now we will show that the set $\mathcal{S}_3$ is locally distinguishable.
	 \begin{prop}
	 	 The set $\mathcal{S}_{3}$ is perfectly distinguishable by LOCC.
         \label{prop_S_3}
	\end{prop}
\begin{proof}
Consider the basis $\{\si{0\pm5}{B}$, $\si{1\pm3}{B}$, $\si{2\pm4}{B}\}$ on Bob's subsystem. Bob performs the projective measurement $\mathcal{M}_{B}=\{P_{1},P_{2},P_{3},P_{4},P_{5},P_{6}\},$ where $P_{j}=|b_{j}\rangle\langle b_{j}|$ and $\{|b_j\rangle\}_{j=1}^{6}$ denotes the above basis. 

For each possible measurement outcome, the corresponding projection either uniquely identifies one of the states in $\mathcal{S}_{3}$ or leaves a pair of mutually orthogonal candidate states. In the latter case, the remaining two states can be perfectly distinguished by a suitable local measurement as established in \cite{Walgate2000}. Thus, irrespective of the measurement outcome, the state can be identified with certainty by a sequence of LOCC. 
\end{proof}

\begin{ex}[$3\otimes3\otimes6$]
Now consider the bipartite set $\mathcal{S}_{4} =\{\kphi{i}{ABC}\}_{i=1}^{14}\cup\{\kpsi{}{ABC}\}\in \mathbf{\mathbf{C}^3 \otimes \mathbf{C}^3\otimes \mathbf{C}^6}$, where 
\begin{equation}
\begin{array}{l}
\hfill\mathcal{S}_{4}\\
\hline\\[-14pt]
\{\kphi{i}{ABC}\move{2}= \tri{\alpha_i}{\beta_i}{\gamma_i}\}_{i=1}^{14},\\
\kpsi{}{ABC}\move{2}= \sum_{i=1}^{4}\ket{w_i\phi_{14+i}}_{ABC},
\end{array}
\end{equation}
with $\vec{w}=(\frac{1}{2},1,-1,-1)$ and $\kphi{j}{ABC}\move{2}= \tri{\alpha_j}{\beta_j}{\gamma_j}$ as:
\begin{longtable}{c|c|c|c}
$j$ & $\alpha_j$ & $\beta_j$ & $\gamma_j$\\
\hline
\endfirsthead

$j$ & $\alpha_j$ & $\beta_j$ & $\gamma_j$\\
\hline
\endhead
1  & $(0,-1,2)$  & $(0,0,1)$   & $\mathbf{(1, 0, 0, 0, 0, -1)}$\\
2  & $(1,0,0)$   & $(-1,1,2)$  & $\mathbf{(2, 1, -1, -1, -1, 2)}$\\
3  & $(0,2,-1)$  & $(1,0,0)$    & $\mathbf{(2, 1, -1, -1, -1, 2)}$\\
4  & $(0,1,0)$   & $(0,-1,2)$   & $\mathbf{(0, 1, 0, 1, 0, 0)}$\\
5  & $(1,2,1)$   & $(1,0,-1)$   & $\mathbf{(1, 0, 2, 0, -2, -1)}$\\
6  & $(1,0,0)$   & $(1,-1,1)$   & $\mathbf{(1, 3, 0, -3, 0, 1)}$\\
7  & $(1,-1,1)$  & $(1,0,0)$    & $\mathbf{(3, -1, 5, -1, -5, -3)}$\\
8  & $(1,0,-1)$  & $(1,0,-1)$   & $\mathbf{(1, 1, 0, -1, 0, 1)}$\\
10 & $(1,0,-1)$  & $(1,1,0)$    & $\mathbf{(1, -1, 1, 1, 1, 1)}$\\
11 & $(-1,1,2)$  & $(1,-1,1)$   & $\mathbf{(0, 0, 1, 0, -1, 0)}$\\
12 & $(1,-1,1)$  & $(0,2,-1)$   & $\mathbf{(0, 0, 1, 0, -1, 0)}$\\
13 & $(1,1,0)$   & $(1,2,1)$    & $\mathbf{(0, 1, 1, -1, 1, 0)}$\\
14 & $(0,1,2)$   & $(1,0,0)$    & $\mathbf{(2, 1, -1, -1, -1, 2)}$\\
16 & $(1,0,0)$   & $(1,1,0)$    & $\mathbf{(2, 1, -1, -1, -1, 2)}$\\
17 & $(1,0,0)$   & $(1,-1,1)$   & $\mathbf{(-3, 1, 2, -1, 2, -3)}$\\
18 & $(0,0,1)$   & $(0,1,0)$    & $\mathbf{(-1, 1, 2, -1, 2, -1)}$\\
\end{longtable}
\end{ex}

Similar to the previous examples, we can avoid the local subsystem of Alice and Bob, as they have prime dimension. Charlie's system, on the other hand, can be considered to be the composition of a qubit ($c_1$) and a qutrit subsystem ($c_2$). Precisely, $\si{0}{C}:=$ $\Si{00}{c_1 c_2}$, $\si{1}{C}:=$ $\Si{01}{c_1 c_2}$, $\si{2}{C}:=$ $\Si{02}{c_1 c_2}$, $\si{3}{C}:=$ $\Si{10}{c_1 c_2}$, $\si{4}{C}:=$ $\Si{11}{c_1 c_2}$, $\si{5}{C}:=$ $\Si{12}{c_1 c_2}$. Take two states, $\kphi{1}{ABC}$ and $\kphi{4}{ABC}$. When any of the subparts $c_1$ or $c_2$ of Charlie's system for both states is discarded, the reduced states will be nonorthogonal. This implies the set $\mathcal{S}_{4}$ is free from local redundancy.
	 
Now we will show that the set $\mathcal{S}_{4}$ is locally distinguishable.
	 \begin{prop}
	 	 The set $\mathcal{S}_{4}$ is perfectly distinguishable by LOCC.
         \label{prop_S_4}
	\end{prop}
\begin{proof}
Consider the incomplete basis $\{\si{0-5}{C}$, $\si{1+3}{C}$, $\si{2-4}{C}\}$ on Charlie's subsystem. Charlie performs the projective measurement $\mathcal{M}_{C}=\{P^C_{1},P^C_{2},P^C_{3},P^C_{4}\}$, where $P^C_{j}=\ketbra{c_j}{c_j}$ for $j=1,2,3$, with $\{\ket{c_j}\}_{j=1}^{3}$ denoting the above basis, and $P^C_{4}=\mathbb{I}_C-\sum_{j=1}^{3}P^C_{j}$. 

\textbf{Case 1:} 
If any of the first three outcomes occurs, Charlie broadcasts the measurement outcome and discards his subsystem. In each case, the resulting post-measurement set consists of at most four mutually orthogonal bipartite product states shared by Alice and Bob. Therefore, Alice and Bob can perfectly distinguish the resulting states by LOCC, since any set of four or fewer bipartite product states is LOCC distinguishable \cite{DiVincenzo2003UPB}. 

\textbf{Case 2:} 
If the fourth outcome occurs, Alice performs the measurement $\{P^A_{1},P^A_{2}\}$, where $P^A_{1}=\ketbra{0}{0}$ and $P^A_{2}=\mathbb{I}_A-P^A_{1}$. If the first outcome occurs on Alice's subsystem, Bob performs the measurement $\{P^B_{1},P^B_{2}\}$, where $P^B_{1}=\ketbra{b}{b}$ with $\ket{b}=\Si{0-1+2}{B}$ and $P^B_{2}=\mathbb{I}_B-P^B_{1}$. If the second outcome occurs, Bob instead performs a rank-1 projective measurement in the standard basis $\{\Si{j}{B}\}_{j=0}^{2}$. In either case, the resulting post-measurement set can be regarded as a subset of a $2\otimes3$ system consisting entirely of mutually orthogonal product states. Hence, the resulting states are perfectly distinguishable by LOCC, since any set of orthogonal product states in a $2\otimes n$ system is locally distinguishable \cite{Bera2024}. Therefore, in all possible measurement branches, the shared state in $\mathcal{S}_{4}$ can be identified with certainty by a sequence of local measurements and classical communication. Hence, the original set is perfectly distinguishable by LOCC.

\end{proof}


\begin{ex}[$2\otimes2\otimes4$]
Now consider the bipartite set $\mathcal{S}_5 =\{\kphi{i}{ABC}\}_{i=1}^{5}\cup\{\kpsi{}{ABC}\}\in \mathbf{\mathbf{C}^2 \otimes \mathbf{C}^2 \otimes \mathbf{C}^4}$, where
\begin{equation}
\begin{array}{l}
\hfill\mathcal{S}_{5}\\
\hline\\[-14pt]
\kphi{1}{ABC}\move{2}= \tri{0}{1}{0-1-2-3},\\
\kphi{2}{ABC}\move{2}= \tri{1}{\minus}{0-3},\\
\kphi{3}{ABC}\move{2}= \tri{\minus}{0}{1+2},\\
\kphi{4}{ABC}\move{2}= \tri{\plus}{\plus}{0+1-2+3},\\
\kphi{5}{ABC}\move{2}= \tri{\minus}{\minus}{0-1+2+3},\\
\kpsi{}{ABC}\move{2}= \tri{\plus}{0}{1+2}-\tri{1}{\plus}{0-3}
 \end{array}
\end{equation}
    \end{ex}

Similar to the previous examples, we can avoid the local subsystem of Alice and Bob, as they have prime dimension. Charlie's system, on the other hand, can be considered as the composition of two qubit subsystems ($c_1c_2$). Precisely, $\si{0}{C}:=$ $\Si{00}{c_1 c_2}$, $\si{1}{C}:=$ $\Si{01}{c_1 c_2}$, $\si{2}{C}:=$ $\Si{10}{c_1 c_2}$, $\si{3}{C}:=$ $\Si{11}{c_1 c_2}$. Take two states, $\kphi{2}{ABC}$ and $\kphi{3}{ABC}$. When any of the subparts $c_1$ or $c_2$ of Charlie's system for both states is discarded, the reduced states will be nonorthogonal. This implies the set $\mathcal{S}_5$ is free from local redundancy.

Now we will show that the set $\mathcal{S}_5$ is locally distinguishable.
	 \begin{prop}
	 	 The set $\mathcal{S}_{5}$ is perfectly distinguishable by LOCC.
         \label{prop_S_5}
	\end{prop}
\begin{proof}
Consider the basis $\{\si{0\pm3}{B}$, $\si{1\pm2}{B}\}$ on Charlie's subsystem. Charlie performs the projective measurement $\mathcal{M}_{C}=\{P^C_{1},P^C_{2},P^C_{3},P^C_{4}\},$ where $P^C_{j}=\ketbra{b_{j}}{b_{j}}$ and $\{\ket{b_j}\}_{j=1}^{4}$ denotes the above basis. He then broadcasts the measurement outcome and discards his subsystem.

Irrespective of the measurement outcome, the post-measurement set forms a set of two-qubit product states. By the Walgate and Hardy's theorem \cite{Walgate2002}, these states in $\mathcal{S}_{5}$ can be perfectly distinguished by a suitable LOCC protocol.
\end{proof}

\section{Mixedness vs local discrimination}
\label{S5}
 We consider two orthogonal states $\rho$ and $\sigma$ acting on some Hilbert space $\mathcal{H}$ such that the spectral decompositions of the states are given by $\rho=\sum_i a_i\ketbra{\phi_i}{\phi_i}$ and $\sigma=\sum_i b_i\ketbra{\psi_i}{\psi_i}$, respectively, with $a_i\neq0$, $\braket{\phi_i}{\phi_j}=\delta_{i j}$, $\braket{\psi_i}{\psi_j}=\delta_{i j}$ and $\braket{\phi_i}{\psi_j}=0$. 

 \begin{lem}
The ensemble $\{\rho,\sigma\}$ are perfectly distinguishable by LOCC if and only if their supports $\{\ket{\phi_i},\ket{\psi_j}\}$ are. Moreover, if the states are perfectly distinguishable, then the measurement that distinguishes the states also distinguishes their supports and vice versa \cite{Bandyopadhyay2012}.
\end{lem}

An unextendible set as a support of a mixed state produces nonlocality in this scenario. In particular, suppose one of the states is a full-rank mixed state supported on a UPB space. Without loss of generality, let's say $\{\ket{\phi_i}\}$ forms an UPB. Suppose there exists an LOCC protocol whereby $\rho$ can be conclusively distinguished. Then there exists a product state $|\phi\rangle$ such that the following equations must be satisfied, $\braket{\phi_i}{\phi}=0, \forall i$ and $\langle\phi| \sigma|\phi\rangle\neq0$. But this is a contradiction with the fact that $\{\ket{\phi_i}\}$ forms an UPB, and therefore the following Lemma holds.

\begin{lem}
	Let $\mathcal{U}$ be an UPB, and let $
\mathcal{S}=\Span{\mathcal{U}}$.
Consider two orthogonal states $\rho$ and $\sigma$ such that $\supp{\rho}=\mathcal{S}$,
$\supp{\sigma}\subseteq\mathcal{S}^{\perp}
$. The ensemble $\{\rho, \sigma\}$ is not perfectly distinguishable by LOCC. 
    Moreover, it is not conclusively locally distinguishable.
    \label{UPB_mixed}
\end{lem}

We now consider local distinguishability of such an ensemble  $\{\rho, \sigma\}$ in the many-copy scenario. That is, we would like to know whether the states $\left\{\rho^{\otimes n}, \sigma^{\otimes n}\right\}$ can be perfectly distinguished by LOCC for some $n \geq 2$. It is already well known for the ensembels contains only of pure states \cite{Bandyopadhyay2011}.

Let $\mathcal{S}_1$ and $\mathcal{S}_2$ be UPBs on $\mathcal{H}_{A_1}\bigotimes\mathcal{H}_{B_1}$ and $\mathcal{H}_{A_2}\bigotimes\mathcal{H}_{B_2}$, respectively. Then $\mathcal{S}_1 \otimes \mathcal{S}_2$ is a UPB on $\mathcal{H}_{A_1A_2} \otimes \mathcal{H}_{B_1B_2}$ \cite{Cubitt2011}. For any finite $n$, therfore the set $\{\ket{\phi_i}\}^{\otimes n}$ forms an UPB in the corresponding Hilbert space. Hence, the Lemma \ref{UPB_mixed} states the following.

\begin{lem}
\label{lemma_3}
	Let $\mathcal{U}$ be an UPB, and let $
\mathcal{S}=\Span{\mathcal{U}}$.
Consider two orthogonal mixed states $\rho$ and $\sigma$ such that $\supp{\rho}=\mathcal{S},
\supp{\sigma}\subseteq\mathcal{S}^{\perp}
$. The orthogonal states $\left\{\rho^{\otimes n}, \sigma^{\otimes n}\right\}$ are not conclusively distinguishable by LOCC for any finite $n$.
\end{lem}

In other words, the ensemble $\{\rho,\sigma\}$ cannot be perfectly distinguished by LOCC, even when an arbitrary finite number of identical copies of the states is available.




We now extend the above construction to the case where the support of the mixed state is generated by a genuinely unextendible product basis. Let $\mathcal{G}$ be a GUPB and $\mathcal{S}=\operatorname{span}(\mathcal{G})$. Since a GUPB is unextendible across every bipartition, its tensor-power construction retains this property for any finite number of copies. Thus, applying the above argument to each bipartition leads to the following corollary.

\begin{cor}
\label{Corollary_1}
Let $\mathcal{G}$ be an GUPB, and let $
\mathcal{S}=\operatorname{span}(\mathcal{G})$.
Consider two orthogonal mixed states $\rho$ and $\sigma$ such that $\operatorname{supp}(\rho)=\mathcal{S},
\operatorname{supp}(\sigma)\subseteq\mathcal{S}^{\perp}
$.
Then the ensemble $\{\rho,\sigma\}$ exhibits genuine nonlocality, in fact, strong nonlocality, even when an arbitrary finite number of identical copies of the states is available.
\end{cor}

This construction provides a useful advantage in the multipartite setting: by choosing the support of the mixed state from a GUPB, we can construct ensembles that exhibit a stronger form of nonlocality than that obtainable from UPB-based constructions. In particular, the resulting ensemble retains its nonlocal character across every bipartition, while the many-copy indistinguishability guarantees robustness even when a finite number of identical copies is available.

Till now, we have discussed the nonlocality associated with UPBs and GUPBs, irrespective of whether the underlying product states are orthogonal or nonorthogonal. We now investigate the robustness of state discrimination in the presence of nonorthogonal product states. In particular, we show that the ensemble $\{\rho,\sigma\}$ exhibits nonlocality against PPT-POVMs when $\rho$ is supported on an nUPB. To formalize this notion, we first recall the definition of PPT-POVM discrimination.

\begin{defin}
Let $\{\rho_i\}_{i=1}^{N}$ be an ensemble of bipartite quantum states on $\mathcal{H}_A\otimes\mathcal{H}_B$. A POVM $\{\Pi_i\}_{i=1}^{N}$ is called a PPT-POVM if $\Pi_i\geq0$, $\Pi_i^{T_A}\geq0$ for every $i$, and $\sum_{i=1}^{N}\Pi_i=\mathbb{I}_{AB}$.
The ensemble is said to be conclusively distinguishable by PPT-POVM if there exists such a measurement satisfying
$
\operatorname{Tr}(\Pi_i\rho_j)=p_i\delta_{ij}$ with some positive $p_i$ for any $1\leqslant i,j\leqslant n$. The perfect discimination is associated with for all $p_i=1$ \cite{Yu2014}.
\end{defin}

\begin{lem}
Let $\mathcal{U}$ be an nUPB in $\mathbb{C}^{2}\otimes\mathbb{C}^{n}$, and let $
\mathcal{S}=\operatorname{span}(\mathcal{U})^{\perp}$.
Then $\mathcal{S}$ is an NPT subspace, i.e., every nonzero state $\rho$ satisfying $\operatorname{supp}(\rho)\subseteq\mathcal{S}$ is NPT.
\end{lem}

\begin{proof}
Since $\mathcal{U}$ is an nUPB, its orthogonal complement $\mathcal{S}$ contains no product state and is therefore a completely entangled subspace. The maximal dimension of a completely entangled subspace in a $d_1\otimes d_2$ system is $(d_1-1)(d_2-1)$ \cite{Parthasarathy2004,Bhat2006}. Hence, for a $2\otimes n$ system,
$
\dim(\mathcal{S})\leq(2-1)(n-1)=n-1.
$

Now let $\rho$ be any nonzero state supported on $\mathcal{S}$. Since its support is contained in $\mathcal{S}$,
$
\operatorname{rank}(\rho)\leq\dim(\mathcal{S})\leq n-1<n.
$
A bipartite entangled state whose rank is strictly smaller than either of its local dimensions is necessarily distillable \cite{Horodecki2003boundentanglement} and hence NPT. Since the local dimensions are $2$ and $n$, we have
$
\operatorname{rank}(\rho)<n=\max\{2,n\}.
$
Therefore, $\rho$ is NPT. Since $\rho$ was arbitrary, every nonzero state supported on $\mathcal{S}$ is NPT, and hence $\mathcal{S}$ is an NPT subspace.
\end{proof}


\begin{lem}
    If $\mathcal{S}\subseteq\mathcal{H}_{A}\bigotimes\mathcal{H}_{B}$ is NPT subspaces, then $\mathcal{S}^{\otimes n}$ is also an NPT subspace in $\mathcal{H}_{A^{\otimes n}}\bigotimes\mathcal{H}_{B^{\otimes n}}$.
\end{lem}

\begin{proof}
It suffices to show that if $\mathcal{S}_1\subseteq\mathcal{H}_{A_1}\otimes\mathcal{H}_{B_1}$ and $\mathcal{S}_2\subseteq\mathcal{H}_{A_2}\otimes\mathcal{H}_{B_2}$ are NPT subspaces, then $\mathcal{S}_1\otimes\mathcal{S}_2$ is an NPT subspace in $\mathcal{H}_{A_1A_2}\otimes\mathcal{H}_{B_1B_2}$.

We prove this by contradiction. Suppose there exists a PPT density matrix $\rho$ supported on $\mathcal{S}_1\otimes\mathcal{S}_2$, so that $\rho^{T_{B_1B_2}}\geq 0$. Consider the reduced state $\rho_2=\operatorname{Tr}_{A_1B_1}(\rho)$. Since $\rho$ is supported on $\mathcal{S}_1\otimes\mathcal{S}_2$, the reduced state $\rho_2$ is supported on $\mathcal{S}_2$. Moreover, using the commutativity of partial trace and partial transpose on the traced-out subsystems, we obtain
\[
\begin{aligned}
\rho_2^{T_{B_2}}
&=\left(\operatorname{Tr}_{A_1B_1}(\rho)\right)^{T_{B_2}}\\
&=\operatorname{Tr}_{A_1B_1}\left(\rho^{T_{B_1B_2}}\right)\\
&\geq 0,
\end{aligned}
\]
where the last inequality follows because the partial trace preserves positivity. Thus, $\rho_2$ is a PPT state supported on $\mathcal{S}_2$, contradicting the assumption that $\mathcal{S}_2$ is an NPT subspace. Therefore, $\mathcal{S}_1\otimes\mathcal{S}_2$ is an NPT subspace.

Applying this result recursively, we conclude that $\mathcal{S}^{\otimes n}$ is an NPT subspace for every finite $n\geq 1$.
\end{proof}

Therefore, every nUPB in $\mathbb{C}^{2}\otimes\mathbb{C}^{n}$ spans a strongly positive-partial-transpose (PPT) unextendible subspace and therby the following lemma holds \cite{Li2017}. 

\begin{lem}
\label{lemma_6}
Let $\mathcal{U}$ be an nUPB in $\mathbb{C}^{2}\otimes\mathbb{C}^{n}$, and let $
\mathcal{S}=\operatorname{span}(\mathcal{U})$.
Consider two orthogonal mixed states $\rho$ and $\sigma$ such that $\operatorname{supp}(\rho)=\mathcal{S},
\operatorname{supp}(\sigma)\subseteq\mathcal{S}^{\perp}
$.
Then the ensemble $\{\rho,\sigma\}$ cannot be conclusively (thereby, perfectly) distinguished by any PPT-POVM, even when an arbitrary finite number of identical copies of the states is available.
\end{lem}

This indistinguishability arises from the nonzero
overlap between the states of an nUPB. Indeed, if
$\operatorname{supp}(\rho)$ is instead spanned by an
oUPB $\{\ket{\phi_i}\}_i$, then $\{\rho,\sigma\}$ can
always be perfectly distinguished by the PPT-POVM
$\{P,\mathbb{I}-P\}$ with
$P=\sum_i \ketbra{\phi_i}{\phi_i}$.

\begin{cor}
\label{corollary_2}
Let $\mathcal{U}$ be an nGUPB in $\mathbb{C}^{2}\otimes\mathbb{C}^{2}\otimes\mathbb{C}^{2}$, and let $
\mathcal{S}=\operatorname{span}(\mathcal{U})$.
Consider two orthogonal mixed states $\rho$ and $\sigma$ such that $\operatorname{supp}(\rho)=\mathcal{S},
\operatorname{supp}(\sigma)\subseteq\mathcal{S}^{\perp}
$.
Then the ensemble $\{\rho,\sigma\}$ cannot be conclusively (thereby, perfectly) distinguished by any PPT-POVM in every bipartition, even when an arbitrary finite number of identical copies of the states is available.
\end{cor}


\section{Nonlocal activation of mixed states}
\label{S6}
In this section, we investigate a different form of hidden nonlocality in mixed-state ensembles. Specifically, we consider an ensemble consisting of one mixed state ($\rho$) and one pure state ($\ket{\psi}$). We will first show that the ensemble perfectly distinguishable under LOCC.  

Let us define $\rho=\sum_i a_i\ketbra{\phi_i}{\phi_i}$ and $\ket{\psi}$, with $a_i\neq0$, $\braket{\phi_i}{\phi_j}=\delta_{i j}$ and $\braket{\phi_i}{\psi}=0$. Then, $\rho$ and $|\psi\rangle$ are distinguishable perfectly via LOCC iff the states $\left\{\left|\phi_i\right\rangle\right\}$ and $\left\{\left|\psi\right\rangle\right\}$ together are distinguishable perfectly by LOCC. Therefore, Propositions (\ref{prop_S_1},\ref{prop_S_2},\ref{prop_S_3},\ref{prop_S_4},\ref{prop_S_5} ) imply the following proposition.
 
\begin{prop}
	The ensemble $\mathcal{E}_k=\{\ket{\psi},\rho\}$, where $\ket{\psi}\in\mathcal{S}_k$ and $\rho$ is a full rank mixed state with $\supp{\rho}= \mathcal{S}_k\smallsetminus\{\ket{\psi}\}$, can be perfectly distinguished by LOCC for each $k=1,\ldots,5$.
    \label{distinguishable_all}
\end{prop}

We have also verified that each ensemble $\mathcal{E}_k$ in Proposition \ref{distinguishable_all} is free from local redundancy, since its support subspaces are also free from local redundancy. We now show how these ensembles exhibit nonlocality under OPLMs in the many-copy scenario.

\begin{prop}
	For each $k=1,\ldots,5$, the ensemble $\mathcal{E}_k=\{\ket{\psi},\rho\}$ are initially distinguishable by LOCC but can be transferred by OPLM to a ensemble $\{\ket{\phi},\sigma\}$, such that $\{\ket{\phi}^{\otimes n},\sigma^{\otimes n}\}$ cannot be conclusively (thereby, perfectly) distinguished by LOCC, for any finite $n$.
\end{prop}
\begin{proof} 

We have constructed the set in such a way that if the last local observer set a two-outcome local measurement $\{P,\mathbb{I}-P\}$, where $P$ is the projection is along the first half of the basis vectors, they achieve the desired activation. In particular if the ensembles (for $k=1,2,3$) containing bipartite states Bob goes first or if the ensembles containing tripartite states (for $k=4,5$), Charlie goes first. Whichever party goes first, if that party has dimension four (for $k=2,4$) then he choose $P=\mathbf{\ketbra{0}{0}+\ketbra{1}{1}}$ or if hs dimesion six (for $k=1,3,5$) then he choose  $P=\mathbf{\ketbra{0}{0}+\ketbra{1}{1}+\ketbra{2}{2}}$.

Consider an arbitrary ensemble $\mathcal{E}_k$. If the first outcome occurs, the supports of the associated mixed state $\sigma$ can be spanned by states of the UPB $\mathcal{U}_k$ and $\ket{\phi}$ be its orthogonal complement. Consequently the Lemma \ref{lemma_3} concludes $\{\ket{\phi}^{\otimes n},\sigma^{\otimes n}\}$ cannot be conclusively distinguished by LOCC, for any finite $n$. On the other hand the post measurement states corresponding to the second outcome is locally equivalent to the first outcome states conclude the rest of the proposition.
\end{proof}

As the sets $\mathcal{U}_4$ and $\mathcal{U}_5$ also form GUPBs, the Corollary \ref{Corollary_1} conclude the next proposition.

\begin{prop}
	For $k=4,5$, the ensemble $\mathcal{E}_k=\{\ket{\psi},\rho\}$ is initially distinguishable by LOCC but can be transferred by OPLM to an ensemble $\{\ket{\phi},\sigma\}$, such that $\{\ket{\phi}^{\otimes n},\sigma^{\otimes n}\}$ exhibits genuine nonlocality, in fact, strong nonlocality for any finite $n$.
\end{prop}

The sets $\mathcal{U}_2$ and $\mathcal{U}_3$ form nUPBs of $\mathbb{C}^{2}\otimes\mathbb{C}^{n}$ and therefore by Lemma \ref{lemma_6} implies the following proposition.
\begin{prop}
	For each $k=2,3$, the ensemble $\mathcal{E}_k=\{\ket{\psi},\rho\}$ are initially distinguishable by LOCC but can be transferred by OPLM to a ensemble $\{\ket{\phi},\sigma\}$, such that $\{\ket{\phi}^{\otimes n},\sigma^{\otimes n}\}$ cannot be conclusively (thereby, perfectly) distinguished by PPT-POVM, for any finite $n$.
\end{prop}

The set $\mathcal{U}_5$ on the other hand, forms an nGUPB, therefore the next proposition follows by the Corollary \ref{corollary_2}.
\begin{prop}
	The ensemble $\mathcal{E}_5=\{\ket{\psi},\rho\}$ are initially distinguishable by LOCC but can be transferred by OPLM to a ensemble $\{\ket{\phi},\sigma\}$, such that $\{\ket{\phi}^{\otimes n},\sigma^{\otimes n}\}$ cannot be conclusively (thereby, perfectly) distinguished in every bipartition by PPT-POVM, for any finite $n$.
\end{prop}

\section{Conclusion}
\label{S7}
The activation of hidden quantum nonlocality via OPLMs provides an operational mechanism to convert locally accessible classical information into locally inaccessible quantum data. However, for pure quantum states, this phenomenon faces an intrinsic limitation in the many-copy scenario. Any set of $n$ mutually orthogonal pure states can be perfectly discriminated by adaptive LOCC protocols using at most $n-1$ copies. Consequently, an eavesdropper with access to a sufficiently large but finite number of copies can perfectly identify the shared state through LOCC. In this work, we overcome this limitation by showing that the inclusion of even a single mixed state enables the activation of nonlocality to persist for an arbitrary finite number of copies.

Our approach centers on constructing orthogonal ensembles $\{\ket{\psi}, \rho\}$, each consisting of one pure state and one mixed state, that are locally distinguishable and free from local redundancy. By applying a suitable single-party OPLM, these ensembles are transformed into post-measurement ensembles $\{\ket{\phi}, \sigma\}$ whose local indistinguishability arises from the unextendibility of the subspace supporting $\sigma$. Specifically, for any finite $n$, the resulting ensembles $\{\ket{\phi}^{\otimes n}, \sigma^{\otimes n}\}$ cannot be conclusively distinguished by LOCC. This persistence follows from the fact that the tensor product of an unextendible product basis remains unextendible. 

Furthermore, extending this framework to multipartite systems reveals that unextendibility across all bipartitions, captured by genuinely unextendible product bases (GUPBs), enables the construction of activated ensembles exhibiting genuine and, in fact, strong many-copy nonlocality. In particular, no state can be eliminated across any bipartition, irrespective of the finite number of copies available, thereby offering a route towards robust security against multi-copy coalition attacks.

Crucially, our results reveal an operational distinction between orthogonal and nonorthogonal unextendible product structures. When the support of the mixed state is spanned by an oUPB, the projectors onto this subspace and its orthogonal complement constitute a PPT-POVM that perfectly distinguishes the corresponding ensemble. In contrast, suitable nUPBs and nGUPBs enable the construction of activated ensembles that remain indistinguishable even under PPT-POVMs. In particular,  the orthogonal complement of any nUPB in $\mathbb{C}^{2}\otimes\mathbb{C}^{n}$ or any nGUPB in $\mathbb{C}^{2}\otimes\mathbb{C}^{2}\otimes\mathbb{C}^{2}$ is NPT across bipartitions. Since tensor products of NPT subspaces remain NPT, the corresponding activated ensembles cannot be conclusively distinguished even under PPT-POVMs for any finite number of copies. In the multipartite case, this indistinguishability holds across every bipartition. Thus, relaxing mutual orthogonality allows us to achieve many-copy indistinguishability beyond LOCC and even under the broader class of PPT-POVMs.

Our findings establish a connection between mixedness, unextendibility, and the activation of hidden nonlocality, highlighting nonorthogonal unextendible product-state structures as a useful resource in many-copy quantum state discrimination. These results may also provide a useful foundation for developing multipartite information-hiding schemes based on the persistence of local indistinguishability.

\section{Acknowledgement}
The author A. Bhunia acknowledges the funding by ANRF-NPDF (File no. PDF/2025/002762). S. Bera acknowledges CSIR, India, for financial support. I. Biswas acknowledges UGC, India, for financial support. The authors I. Chattopadhyay and D. Sarkar acknowledge the work as part of FIST initiatives by DST India.
\bibliography{ref}
\end{document}